\documentclass[preprint
 amsmath,amssymb,
 aps,
 twocolumn,
]{revtex4-2}

\usepackage{color}
\usepackage{amsmath}
\usepackage{graphicx}
\usepackage{dcolumn}
\usepackage{bm}
\usepackage{textgreek}

\begin{document}

\preprint{APS/123-QED}

\title{SHERPA: an indirect geometry neutron spectrometer concept with a time-focusing energy analyzer and polarization analysis}
\author{G\o{}ran J. Nilsen}
 \email{goran.nilsen@stfc.ac.uk}
\author{Ian P. Silverwood}%
 \email{ian.silverwood@stfc.ac.uk}
\author{Kirill Nemkovski}%
\author{Adrien Perrichon}%
\thanks{Present Address: European Spallation Source ERIC, Box 176, SE-221 00 Lund, Sweden}
\author{Mona Sarter}%
\author{Stewart F. Parker}%
\author{Victoria Garcia Sakai}%
\author{J. Ross Stewart}%
\author{Robert I. Bewley}%
 \email{robert.bewley@stfc.ac.uk}
\affiliation{%
 ISIS Neutron and Muon Source, Rutherford Appleton Laboratory, Didcot OX11 0QX, United Kingdom
}%

\date{\today}

\begin{abstract}
SHERPA (Spectrometer for High Energy Resolution Polarization Analysis) is a concept for a new indirect-geometry time-of-flight neutron spectrometer designed to enable routine polarization analysis for high-resolution quasi-elastic neutron scattering studies of energy materials, soft matter, and biological systems. The concept combines a double-elliptical focusing guide with a novel time-focusing secondary spectrometer that exploits the prismatic effect of mosaic pyrolytic graphite analyzer crystals. By focusing reflected neutrons in time onto the pixels of a position-sensitive detector, the wavelength acceptance of the secondary spectrometer is substantially increased while maintaining an energy resolution of $\sim 12-17~$\textmu eV, depending on sample height. Designed to replace the IRIS spectrometer at ISIS, SHERPA is expected to deliver an approximately $200$-fold increase in count rate, providing the flux required to make polarization analysis a practical and routinely available experimental capability rather than a specialist technique. Typical measurement times are expected to range from minutes for strongly scattering samples to less than an hour for weakly scattering systems. The instrument is optimised for powders and non-crystalline materials, offering a mean $Q$ resolution of $0.13~$\AA$^{-1}$ that can be adjusted through the use of incident slits and secondary collimation. Polarization analysis will be implemented using supermirror polarizing and analyzing devices, which will ensure both rapid changeover between polarized and unpolarized operating modes and reliable user operation.
\end{abstract}

\maketitle


\section{Introduction}
Quasi-elastic neutron scattering (QENS) is a powerful and versatile technique for investigating the dynamics of condensed matter systems on atomic time- (ps to ns) and length-scales (\AA{} to $\sim10$nm). It has therefore been applied to a wide range of systems, including polymers, liquids, molecular crystals, and host-guest systems, including catalysts. A common feature of many of these is that they contain a large atomic fraction of $^1$H, which has a strong spin incoherent scattering cross section for neutrons, rendering experiments viable even on instruments with relatively modest count-rates. On the other hand, there has been a strong recent upsurge of interest in applying QENS to biological systems and energy materials; since both of these scatter weakly -- it is difficult to prepare large sample quantities in the case of the former, while the scattering cross sections of the mobile species (\textit{e.g.} Li$^+$, Na$^+$) are small in the latter -- current instrumentation is often stretched to its limits or beyond for such experiments. As such, there is a strong case for improving the count-rate of current instrumentation by at least an order of magnitude, while maintaining a good resolution $<20~$\textmu eV to access the dynamic processes of interest over the full range of systems discussed above.

The coexistence of coherent and incoherent scattering, in particular in the context of increasing sample complexity, presents additional challenges for the analysis of QENS data. To give a few examples from the fields discussed above, disentangling the incoherent signal of a protonated protein from a deuterated buffer has been shown to be difficult over a wide range in momentum transfer $Q$ by conventional means \cite{Sarter2024,Nidriche2024}, while observing the coherent (collective) dynamics of acyl tails of lipid molecules in bilayer systems requires suppression of the incoherent cross section \cite{Nagao2023}. Regarding energy materials, both $^7$Li$^+$ and Na$^+$ have nearly identical coherent and spin incoherent cross sections \cite{Gupta2020}. A possible solution to these problems is to use the fact that spin incoherent and coherent scattering can be separated using polarized neutrons. This technique has recently been demonstrated on a range of systems using the LET instrument at ISIS \cite{Nilsen2017,Cassella2019}. However, the penalty to the count rate incurred by polarizing the incident beam and analyzing the polarization of the scattered beam means that even larger gains in count rate are required to study the types of system discussed above. To achieve routine polarization analysis on small or weakly scattering samples, it is thus necessary to improve the count-rate by around two orders of magnitude over current instrumentation.

To achieve this, it is important to first observe that indirect geometry spectrometers, which typically use reflection from crystals like pyrolytic graphite (PG) and silicon (Si) to fix the final energy, are intrinsically more efficient than direct geometry instruments \cite{Faro}. This is because the energy resolution of the former is proportional to the full instrument length, while the resolution of the latter depends predominantly on the secondary (sample-detector) flight path \cite{Bewley2021}. Therefore, for a given energy resolution, a larger wavelength band, $\Delta \lambda$, can be accepted in the case of an indirect spectrometer, yielding a higher count rate. Since the wavelength band is related to the energy resolution, $\Delta E/E = 2\Delta\lambda/\lambda$, the high energy resolution requirement of QENS implies that the absolute $\Delta \lambda$ should be small, implying a reduced count-rate. In particular, the wavelength acceptance of the secondary spectrometer 
\begin{align}
\Delta \lambda_f = \mu \lambda_f \cot{(\varphi)},
\label{eq:secondary_dl}
\end{align} 
\noindent implies that the analyzer crystal mosaic $\mu$ should be small and the Debye reflection angle $\varphi$ large, ideally near backscattering ($\varphi \sim 90^\circ $).

\begin{figure}[t]
\includegraphics[width=0.35\textwidth]{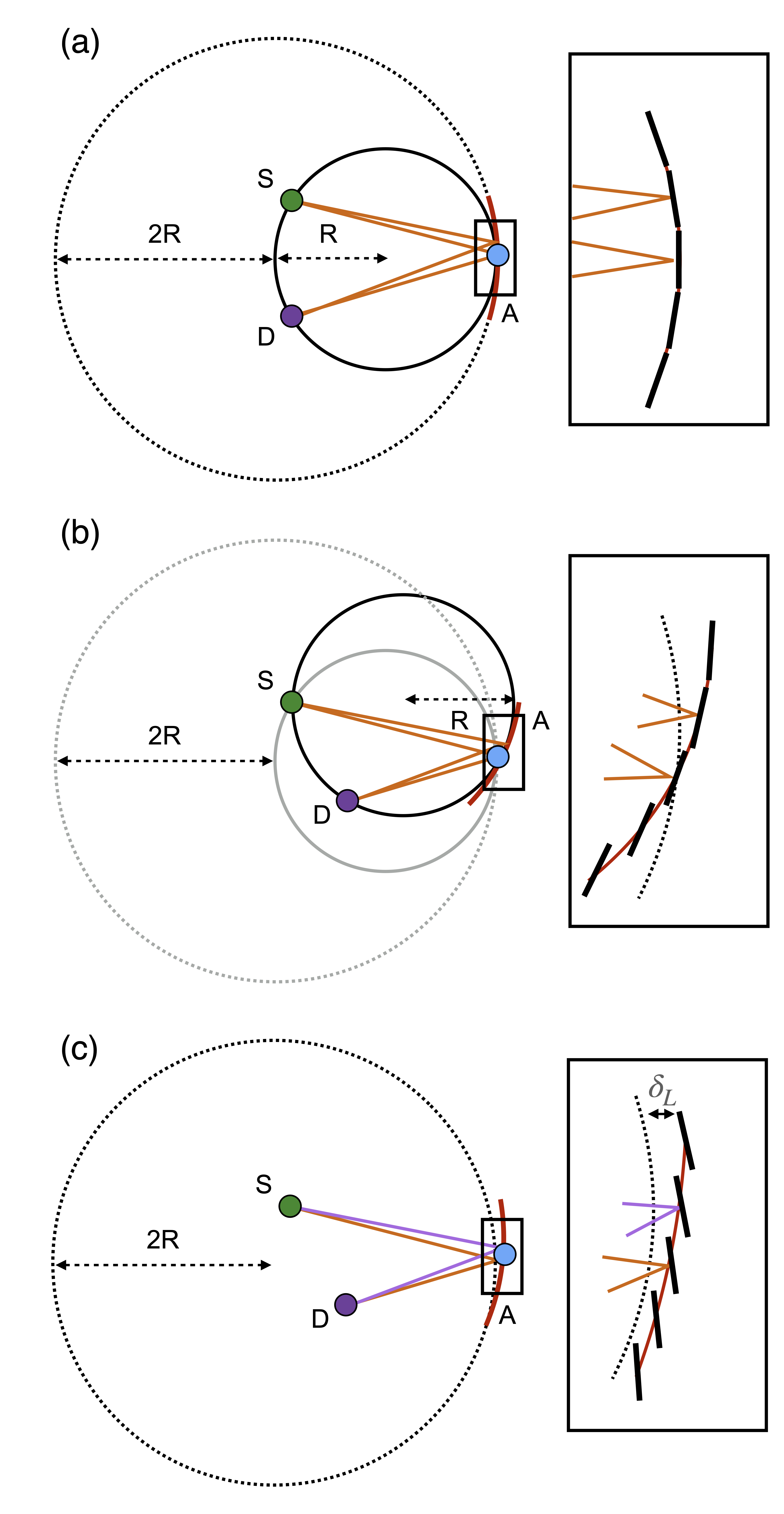} 
\caption{\label{fig:Rowlands} (a) Depiction of the Rowland (or Johann) geometry for the secondary spectrometer. The sample is indicated by the green circle, the crystal at the centre of the analyzer array by the blue circle, and the detector by the purple circle. These all lie on the inner Rowland circle of radius $R$. The inset shows the arrangement of the analyzer crystals; each crystal is represented by a black line segment lying tangential to a circle of radius $2R$. (b) Asymmetric Rowland geometry. The sample, analyzer, and detector lie on a new Rowland circle (black solid line) versus the original circle (grey solid line), but the distances between the sample and analyzer and between the analyzer and detector are now different. While this geometry maintains a the same final energy (orange lines in inset), the path-length differences between the individual crystals that make up the analyzer introduce an error in the time of flight, and hence in the energy resolution. (c) The time-focusing geometry. Here, each crystal is shifted such that the time of flight between the source and detector is the same for each crystal in the analyzer. This changes the final energy of the analyzer crystal, as indicated by the different colours of the rays in the inset. The original outer Rowland circle for the bottom crystal in the analyzer remains for reference.}
\end{figure}

The count-rate losses incurred by the conventional backscattering geometry can be overcome by making use of the prismatic effect effect of the analyzer crystals \cite{Bewley2021,Faro}; each crystal in the secondary spectrometer acts as a prism for the scattered beam, reflecting a distribution of wavelengths given by the crystal mosaic into a range of angles given by Bragg's law $\lambda_f=2d\sin{(\varphi)}$ and $\mu$. If the crystals are then aligned such that each reflected final wavelength (energy) hits a given pixel of a position sensitive detector (PSD), the energy resolution can be decoupled from the crystal mosaic, allowing for both larger $\mu$ and $\varphi$ set further away from backscattering, hence increasing the acceptable wavelength band and therefore the count-rate. As shown in Figure~\ref{fig:Rowlands}, this is achieved by placing the analyzer crystals on the so-called Rowland circle, where the path-lengths between sample and detector are identical for all crystals. This concept has been exploited in the MUSHROOM instrument, at the time of writing under construction at ISIS, as well as the FARO concept, which adapts the geometry to the resolution requirements for QENS \cite{Faro}. The gain in the latter case was estimated as a factor $\sim 30$ for the same resolution versus a current instrument that uses a conventional secondary spectrometer. However, the large crystal mosaic combined with the requirement that the detector be placed far from the analyzer in the FARO geometry results in a significant degradation of the $Q$-resolution.

Here, we present the SHERPA concept, where the $Q$-resolution is partially restored by moving the detector closer to the analyzer, and adopting a new time-focusing geometry in which the sample, analyzer, and detector no longer lie on the Rowland circle. This implies different distances from the sample to the detector, and hence different final neutron wavelengths for each crystal. By focusing the reflected beam from each crystal in time, the energy resolution is preserved, although now only for a single energy transfer $E=\hbar\omega$. In Section II, we will introduce the resolution of indirect geometry spectrometers. We will then turn to the FARO concept in Section III, explaining in more detail the decoupling of the energy resolution from the analyzer crystal mosaic and the remaining contributions to the secondary resolution, then discussing the implications of this instrument geometry on momentum transfer resolution. In Section IV, we will use analytical calculations to show that the momentum transfer and energy resolution can be simultaneously optimized by changing to a time focusing geometry, where the spread in time-of-flight from the source to each detector pixel is minimized. Although this implies a degradation of resolution at large energy transfers, we will show that these effects are negligible for the case of quasi-elastic scattering. This general argument will be extended to the more realistic case of the SHERPA instrument in Section V: First, the instrument and its components will be introduced, then we will show results of Monte-Carlo ray-tracing simulations for realistic instrument and sample parameters. Through these, we will demonstrate that a performance gain of $\sim 200$ versus the current IRIS instrument is possible while improving the energy resolution for most samples. Although the $Q$-resolution remains lower than IRIS even when making use of time-focusing, we will argue that this is not relevant for the majority of systems considered above. However, the $Q$-resolution will be made adjustable to account for the remaining cases. We will conclude by discussing some possible applications of the instrument in Section VI.

\section{Indirect geometry time-of-flight spectroscopy}
We will begin by reviewing the components contributing to the resolution of a conventional indirect time-of-flight spectrometer placed on a pulsed source like ISIS. The energy resolution $\Delta E$ is then
    \begin{align}
    \label{eq:DeltaE}
        \Delta E&=2 \left\{E_i^2 \left[ \left(\frac{\Delta t_i}{t}\right)^2 \right]\right. + \nonumber \\
        &\left.  E_f^2 \left[ \left(\frac {\Delta t_f}{t}\right)^2 + \left(\frac {\Delta d}{d}\right)^2 +\left(\Delta\varphi\cot{(\varphi)}\right)^2\right]\right\}^{1/2},
    \end{align}

Where the first set of square brackets represents the primary (moderator to sample) resolution and the second set of square brackets gives the secondary resolution (sample to detectors). $E_i$ and $E_f$ are the incident and final energy of the neutron, $\Delta t_i$ and $\Delta t_f$ are the time uncertainties in the primary and secondary spectrometer, respectively, and $t$ is the total time-of-flight of the neutron from moderator to detector. The term $\frac{\Delta d} {d}$ represents uncertainty in the crystal lattice spacing of the analyzer -- this will be ignored later due to its small size relative to the other terms. The final, and usually dominant, term represents the effect of the uncertainty in the Bragg angle of neutrons scattering from the analyzer crystals with an average Bragg angle of $\varphi$. Several terms can contribute to $\Delta \varphi$, including the sample and detector (pixel) size, and the mosaic spread $\mu$ of the analyzer crystals.

As stated above, to achieve the high energy resolution necessary for QENS, the final term can be minimized by increasing $\varphi$ to near $90^\circ$. In practice, most spectrometers place the detectors just above and below the sample position using a $\varphi$ of around 87$^\circ$ or 88$^\circ$. The count-rate of such a spectrometer is proportional to the wavelength spread accepted by the analyzer crystals, as given by Equation~\ref{eq:secondary_dl}. High resolution usually implies increasing $\varphi$ closer to $90^\circ$  which reduces the wavelength acceptance and, therefore, the count-rate. This is the usual trade-off between resolution and flux. Typically, an optimal compromise between count rate and energy resolution is obtained by matching the primary and secondary resolutions. 

\section{FARO: Flux and resolution optimized}
\label{sec:faro}
\subsection{Energy resolution}
It is possible to simultaneously achieve a good energy resolution and high count rates by encoding the spread of wavelengths scattered from the crystal analyzer with the position along a position sensitive detector, analogously to how energy transfer is encoded by polarization in neutron spin echo. This type of encoding was first proposed for CAMEA \cite{Groitl2016}, and more recently a concept for a high resolution spectrometer called FARO \cite{Faro}, where it was achieved using a geometry that placed the sample, analyzer, and detector on a circle of radius $R$ called the Rowland circle (see Figure \ref{fig:Rowlands}(a,b)). The crystals that make up the analyzer are then placed on a larger circle of radius $2R$, which provides nearly equal reflection angles $\varphi_j$ for each crystal $j$. Beyond focusing neutrons of the same energy scattered from the entire analyzer to the same pixel of the detector, the Rowland geometry also ensures that the final path length from sample to detector pixel is constant, thus minimizing the second term in Equation~\ref{eq:DeltaE}. 

Each detector pixel now has a different wavelength/final neutron energy, and so must be analyzed separately, converted to energy transfer and then summed with the rest of the pixels to arrive at the final spectrum. This means that the mosaic spread of the crystals makes no contribution to $\Delta E$, implying that the count rate can be increased by using large mosaic crystals without the usual penalty in energy resolution. Although the crystal mosaic does not contribute to $\Delta \varphi$ in Equation~\ref{eq:DeltaE}, the contributions from the sample and detector pixel size remain. These can be minimized by making the sample to analyzer distance large and minimizing the sample height and pixel size. In fact, $\Delta \varphi$ can be made so small that the $\cot{(\varphi)}$ term can be relaxed in  \ref{eq:DeltaE} to optimally match the secondary resolution to the primary, implying further count-rate gains. In the case of FARO, with $\mu =2^\circ$ and $\varphi = 80^\circ$, count rate gains of nearly $30$ over a traditional Si(111) backscattering instrument could be achieved for a similar energy resolution. 

\subsection{Momentum transfer resolution}
The $Q$ resolution contains contributions from the primary spectrometer (divergence) and the secondary spectrometer, where the sample and analyzer/detector size, as well as the mosaic spread of the analyzer crystals all contribute. To boost the count-rate, the FARO concept uses crystals with a very large mosaic spread, and to be able to utilize the prismatic effect, the Rowland geometry forces the detectors to be distant from the analyzers, at a small radial distance from the sample. Since both of these factors increase the angular spread of the scattered beam on the detector, the $Q$-resolution is greatly degraded; if we assume the FARO geometry with the same parameters as the proposed SHERPA instrument, namely a $1.4$~m sample-analyzer distance, a Gaussian mosaic with full-width half-maximum (FWHM) $\mu=2^\circ$, an analyzer Bragg angle of $74^\circ$, the detectors would be at a radius of $31$~cm from the sample position position on the Rowland circle. Neutrons hitting a single spot on the analyzers would reflect to create a Gaussian spread on the detector with a $7.7$~cm full width half maximum. This subtends about $14.3^\circ$ on the detectors at 31~cm radius which equates to an in plane $\Delta Q= 0.25~$\AA$ ^{-1}$ at the elastic line ($E_f=1.94$~meV) for a small scattering angle $2\theta \sim 10^\circ$. This is much worse than that achieved on existing spectrometers, and it would degrade further when the effect of the primary beam divergence and, particularly, the vertical height of the analyzer are included.

The $Q$-resolution can be recovered by moving the detector closer to the analyzer, hence reducing the angular spread on the detector due to the mosaic. However, this leads to a rapid degradation in the energy resolution. This is true both when the detector is moved away from the focal point (the beam is under-focused), as well as for the so-called asymmetric Rowland geometry, where the energy focusing is preserved, but where large differences in path-lengths between sample and detector for different crystals in the analyzer array also result in large spreads in time-of-flight, and hence poor energy resolution (Figure~\ref{fig:Rowlands}, top). However, it will be shown in the next section that it is possible to obtain a reasonable $Q$ resolution while retaining the energy resolution and count rate of the FARO concept by employing a new time-focusing geometry for the crystals. SHERPA has detectors positioned at 65 cm radius from the sample giving a much reduced in plane $\Delta Q= 0.08~$\AA$ ^{-1}$ using the same arguments used above for FARO.  However, other contributions, in particular the vertical analyzer size increase this value as shown later in later simulations.

\section{Time-focusing geometry}
To move the detectors closer to the analyzer, and hence improve the $Q$ resolution, while still maintaining a good energy resolution, it is necessary to move away from symmetric and asymmetric Rowland geometries mentioned previously. Instead, each crystal in the analyzer can be arranged such that the reflected neutrons arrive in the same detector pixel at the same time \textit{i.e.} time-focusing. Because the path length between the sample and detector pixel is no longer the same for any pair of crystals in the time-focusing geometry, it is necessary to relax the condition that each crystal analyzes the same final energy. The time-focusing condition for a pair of crystals $j,k$ in the analyzer is written:

\begin{equation}\label{eq:tf_condition_inel}
        L^{\text{ms}}{\lambda_{j}^i}+L^{\text{sd}}_{j,z}{\lambda_j^f}=
         L^{\text{ms}}{\lambda_{k}^i} +L^{\text{sd}}_{j,z}{\lambda_k^f}
\end{equation}

where $L^{\text{ms}}$ is the distance between the moderator (or pulsing chopper in the case of a continuous source) and sample, $L^{\text{sd}}_{j,z}$ is the distance between the sample and detector pixel $z$ for the $j^{\textnormal{th}}$ crystal at angle $\varphi_j$ which analyzes neutrons of wavelength $\lambda _j^f$ (or equivalently energy $E_j^f=C/(\lambda _j^f)^2$, with $C=81.81$ mev~\AA$^2$). The time-focusing condition can only be satisfied for a single $\Delta E$, and in the case of a QENS spectrometer optimized for $\Delta E=0$ should only be valid near the elastic line. Given $\Delta E_{j,z}=\Delta E_{k,z}=0$, the time-focusing condition becomes:
    \begin{equation}\label{eq:tf_condition}
        (L^{\text{ms}}+L^{\text{sd}}_{j,z})\lambda_{j}=(L^{\text{ms}}+L^{\text{sd}}_{k,z})\lambda_{k}
    \end{equation}

We will dedicate the rest of the section to understand how to practically implement the above condition by selecting appropriate values of $L^{\text{sd}}$ and $\lambda$ for each crystal in an array, as well as the effect on the energy resolution of deviations from perfect elastic scattering. 
    
\subsection{Time-focusing: resolution and optimization}
To estimate the dependence of the energy resolution on the analyzer geometry and energy transfer in the time-focusing geometry, we begin by rewriting the general time-focusing condition above in terms of the shift in analyzed energy $\delta_{E^f}=E_k^f-E_j^f$ between the crystals $j,k$, as well as the shift in sample-detector distance $\delta_L=L^{sd}_{k,z}-L^{sd}_{j,z}$. The difference in the time-of-flight $\delta t_{j,k}=t_k-t_j$ of the signal from crystals $j,k$ due to an inelastic process with energy transfer $\Delta E$ may then approximated by a Maclaurin expansion to first order around the point $\delta_E=0,~\delta L=0$ (\textit{i.e.} we use the Rowland geometry as a starting point), yielding the following expression:
    \begin{equation}
        \Delta t_{j,k}=C_2\left[\frac{\delta_{L}}{\sqrt{E_j}}-\delta_{E}\left(\frac{L^{ms}}{2(E_j+  E)^{3/2}}+\frac{L^{sd}_{j,z}}{2E_j^{3/2}}\right)\right]
        \label{eq:tf_res}
    \end{equation}
where $C_2=2285~$\textmu s(meV)$^{1/2}$m$^{-1}$ is a conversion constant. When the two terms in this Equation~are matched, we obtain perfect time focusing. From the signs of the terms in the equation, any increase in sample-detector distance ($\delta_L>0$) has to be compensated by an increase in the analyzed neutron energy (velocity), and vice versa.

Starting from the geometry in Figure~\ref{fig:Rowlands}(a), a small horizontal displacement of the detector towards the analyzer implies a larger $L_j^{sd}$ at the top of the analyzer versus $L_k^{sd}$ at the bottom, and hence $\delta_L<0$. In addition $\varphi_{j,k}$, and hence the final energies $E_{j,k}$, of the crystals must be changed to focus on the new detector center; here, both increase due to moving further from backscattering. To match the terms, $\varphi$ needs to be increased ($E^f$ reduced) for $k$ relative to $j$. We can achieve this by either rotating the crystal $k$, or displacing it by a small additional distance $\delta_L^\prime$ towards the detector, which simultaneously modifies $\delta_L$ and $\delta_E$. To maximize the count-rate, it is preferable to do the latter, as this maintains the symmetric reflection geometry of the original Rowland configuration, where the peak reflectivity of each crystal is focused to the same detector pixel $z$. Practically, this means that each crystal may only be translated along its plane normal. It also means that $\delta_E$ and $\delta_L$ are directly coupled. Doing this for each pair of crystals in the array, the final configuration ends up resembling an intermediate condition between the symmetric and asymmetric Rowland geometries (see Figure~\ref{fig:Rowlands}(c)). 

For a typical $L_{ms}$ of $30$~m and $L_{sd}$ of $2$~m, a scattering event with $\Delta E = 0.5$~meV implies a time error of $46~$\textmu s for two crystals with $\delta L=0.2$~m and $\delta E=0.024$~meV (chosen to satisfy Equation~\ref{eq:tf_condition} for elastic scattering), which translates into an energy resolution term of $\sim 4$~\textmu eV using Equation~\ref{eq:DeltaE}. Given the likely magnitude of the other terms, particularly the primary contribution, this suggests that the $E$ term should not cause a dramatic degradation of resolution. On the other hand, the defocusing error increases in proportion to the deviation from Rowland geometry, as well as with the number of crystals in the array, as this implies larger distributions of $\delta_L$ and $\delta_E$. For very large analyzers with very large $\delta_L$ between the crystals, it may therefore become relevant again.

In order to gauge the performance of the time-focusing geometry in both energy transfer and momentum for a more realistic instrument geometry, including cases where the deviation from Rowland geometry is much larger, we will now introduce the SHERPA concept and simulate the energy resolution and other quantities for a simplified instrument using ray-tracing simulations in \texttt{McStas} \cite{Willendrup2020,Willendrup2021}.

\section{SHERPA}
\subsection{SHERPA and IRIS}
SHERPA is intended to replace the existing IRIS instrument on the first target station (TS1) at the ISIS neutron facility. IRIS is located on the N$6$ port, facing the TS1 H$_2$ moderator. Its primary spectrometer consists of $34.59$ m-long curved ($R=2350$ m) nickel-coated guide with an $m=2$ straight section at the beginning of the guide and an $m=2$ focusing section leading to the sample position. Disc choppers at $6.3$~m and $10$~m select a $\sim 2$~\AA{} wavelength band, giving access to a dynamic range $\pm0.4$~meV versus the elastic line (this can be shifted by re-phasing the choppers). The beam size at the sample position, $36.54$ m away from the moderator, is $20\times 30$ mm$^2$. The secondary spectrometer consists of an array of PG crystals ($\mu=0.8^\circ$) set at $0.85$~m from the sample position in very near backscattering geometry, with $\varphi = 87.5^\circ$. The analyzer covers angles between $2\theta = 25^\circ$ and $160^\circ$ in the horizontal plane, and $12^\circ$ out of plane. The detector comprises $51$ non-position sensitive ZnS:Ag scintillators that are $1$~cm wide and around $5$~cm tall. The $|Q|$-resolution at a scattering angle of $40^\circ$ is $\Delta Q \sim 0.1~$\AA$^{-1}$.

The length of the IRIS instrument and the time-width of the moderator emission at wavelengths corresponding to pyrolytic graphite near backscattering $\lambda \sim 6.7$~\AA\ gives a primary contribution to the resolution of $\sim 10$~\textmu eV. Assuming the secondary spectrometer is optimized to match the primary resolution (see Equation~\ref{eq:DeltaE}), this implies a total resolution of approximately $14\ $\textmu eV, close to the actual resolution of $17.5\ $\textmu eV. More details about the IRIS instrument and its upgrade history may be round in references \cite{Carlile1992,Carlile1994,iris_analyzer1,iris_analyzer2,Adams2005}.

\subsection{Instrument specification}
\label{section:specification}
The SHERPA design aims to achieve a two order of magnitude count-rate gain over IRIS while preserving $\Delta E=17.5$~\textmu eV for PG(002) and the same sample dimensions. This will be achieved by replacing the guide with a modern double-elliptical design and exploiting the time-focusing geometry, as discussed in the previous sections. Using the latter, the increased mosaic of the analyzer crystals is expected to degrade the $Q$ resolution versus IRIS. The question then becomes how much degradation is acceptable; to establish this, we consider that the geometric information for both localized and long-ranged diffusion in the case of incoherent scattering is typically contained in one or more spherical Bessel functions characterized by a length $r$ (\textit{e.g.} a jump length for diffusion or a molecular radius for molecular rotation).

 

\begin{figure}
    \centering
    \includegraphics[width=\linewidth]{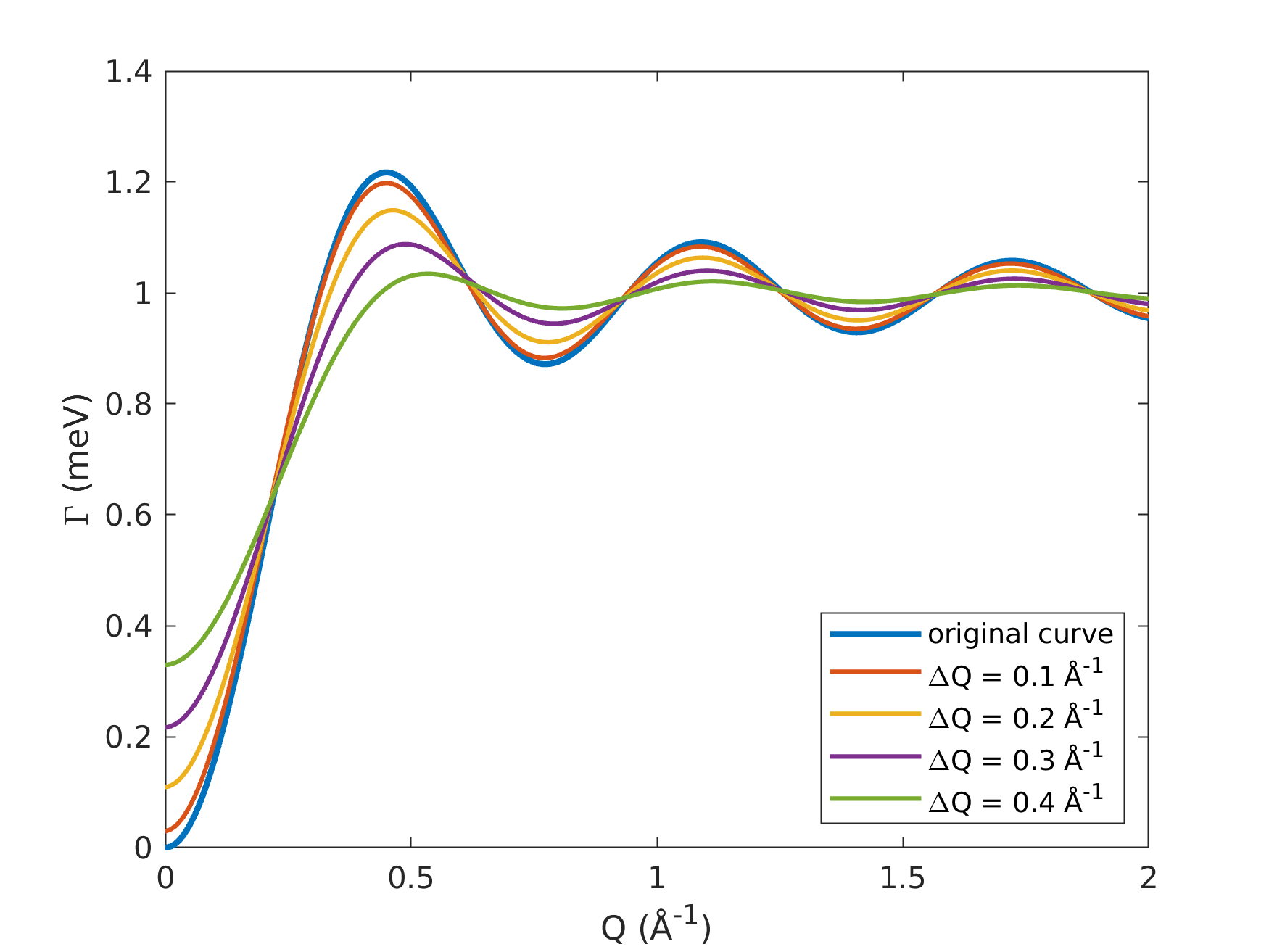}
    \caption{$0^{\textnormal{th}}$ order Bessel functions plotted for $r=10$\AA{} and broadened with a $Q$-independent Gaussian resolution of FWHM width $\Delta Q = \{0,0.1,0.2,0.3,0.4\}$~\AA. A $Q$-resolution of around $0.1$~\AA{} is required to reproduce the original curve with good fidelity.}
    \label{fig:bessel_qres}
\end{figure}

If the features of these functions can be resolved without significant distortion, the $Q$ resolution can be considered sufficient. For a $0^{\textnormal{th}}$ order Bessel function and a small $r=2$~\AA{}, little distortion of the function is observed until the $Q$ resolution exceeds $\Delta Q = 0.4~$\AA$^{-1}$. This suggests that $\Delta Q$ can be relaxed on SHERPA versus IRIS, at least for samples with these characteristics. When studying even longer jumps or larger molecules, around $10$~\AA{}, a significantly better resolution of $\Delta Q=0.1~$\AA$^{-1}$ is required to avoid smearing the features in $j_0(Q)$ (see Figure~\ref{fig:bessel_qres}). Being able to access these length-scales may be necessary to investigate materials like metal-organic frameworks (MOFs) and zeolites, as well as the motions of larger molecules. A higher $Q$ resolution may also be required to resolve coherent motions, the energy width of which are in some cases modulated as $S(Q)$. Based on these arguments, the baseline configuration of the instrument should have a $\Delta Q_{\mathrm{max}}=0.3~$\AA$^{-1}$ (and better if possible), with an option to reduce this to $\Delta Q_{\mathrm{max}}=0.1~$\AA$^{-1}$ for cases like that depicted in Figure \ref{fig:bessel_qres}.

Finally, IRIS currently offers a PG(004) mode, with a poorer energy resolution ($\sim 60$~\textmu eV) but a wider $Q$-range (up to $\sim 3.5$~\AA$^{-1}$). Based on: \textit{(i)} the relatively low current usage of this mode; \textit{(ii)} the technical challenges of optimizing the secondary spectrometer and polarization system for PG(002) and PG(004) simultaneously; \textit{(iii)} the availability of this option on other instruments, the optimization will be carried out with respect to PG(002). This will require effective suppression of the PG(004) reflection to a level of at least 10$^{-4}$, achieved with installation of a beryllium filter, as currently used on IRIS. 


The final list of requirements for the unpolarized mode of SHERPA thus reads:
\begin{itemize}
    \item At least $100\times$ IRIS count rate
    \item 17.5~\textmu eV resolution ($\Delta E$ FWHM) for a 3~cm tall sample.
    \item Similar $Q$ range to current PG(002) instruments: $0.2<Q<1.8~$\AA$^{-1}$    
    \item Maximum $Q$ resolution $\Delta Q$ = 0.3~\AA $^{-1}$ 
    \item Controllable $Q$-resolution down to $\Delta Q = 0.1~$\AA$^{-1}$.
    \item Suppression of the PG(004) reflection to the level of $10^{-4}$
\end{itemize}

The requirements for the polarization system will be discussed in Section \ref{sec:polarization}.

\subsection{McStas simulations}
\subsubsection{Primary Spectrometer}
\label{sec:primary}
\begin{figure*}[tb]
\includegraphics[width=\textwidth]{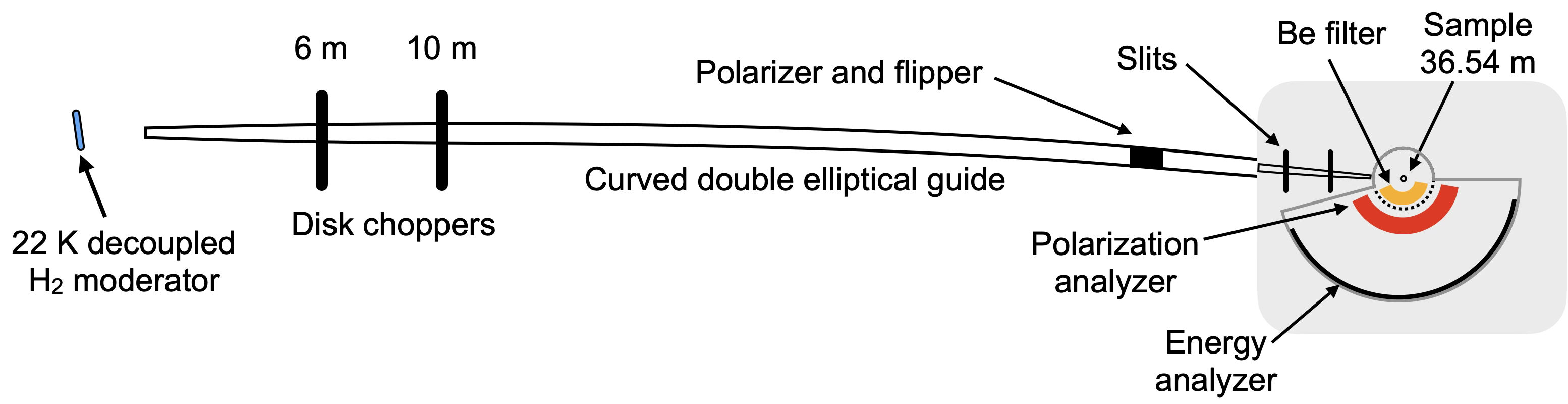}
\caption{\label{fig:layout} Layout of the SHERPA instrument. Note that the scale and aspect ratio changes in the region around the secondary spectrometer, highlighted in grey.}
\end{figure*}

The guide for SHERPA is based on the double-elliptical curved design conceived for the upgrade of the OSIRIS spectrometer \cite{Perrichon2022}. The guide parameters were simulated in \texttt{McStas} assuming the same length, approximate physical footprint, and chopper positions as the existing IRIS guide (see Figure \ref{fig:layout}). The intensity was maximized on a $1\times 1$~cm$^2$ ($w\times h$) spot at the sample position for the wavelength band $4.5–7.6$~\AA, corresponding to a broad range of energy transfer $\sim -0.5~$meV$ < E < 2~$meV for the PG (002) reflection. The justification for the small beam-spot is the expectation that average sample sizes on SHERPA will be small, as well as the strong coupling between the sample size and the energy resolution when using the prismatic effect (see Section \ref{sec:faro}). To obtain the gain factor of the new guide, the existing IRIS guide was also simulated.

\begin{figure*}[tb]
\includegraphics[width=0.95\textwidth]{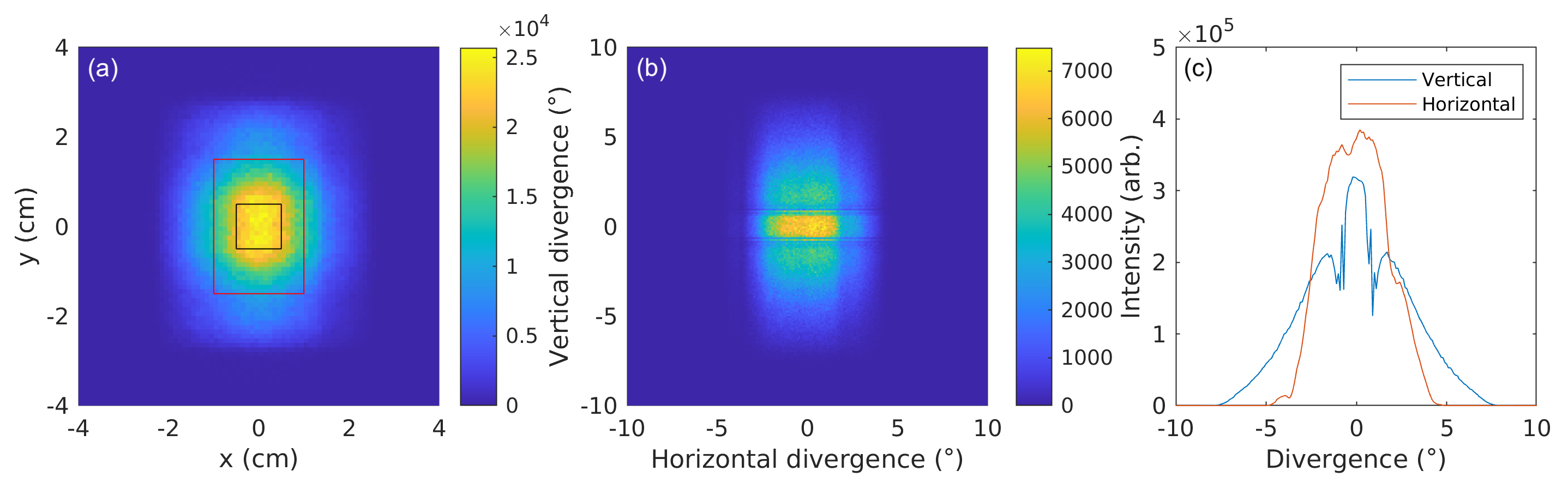}
\caption{\label{fig:psd_div} (a) Map of beam intensity at the sample position for the optimized guide parameters. The intensity has been integrated over the wavelength range $\lambda_i=4.5-7.6$\AA{}. The red rectangles represent the $2\times 3~$cm$^2$ (width$\times$height) and $1\times 1~$cm$^2$ beam spots discussed in the text. (b) Horizontal ($x$) and vertical ($y$) divergence at the sample position. (c) The integrated divergence profiles along the horizontal and vertical directions. For the ray-tracing simulations of the secondary spectrometer, the divergence components from the primary spectrometer were modeled by top-hat functions with full-width half maxima of 6$^\circ$ and 10$^\circ$, respectively.}
\end{figure*}

The simulated beam intensity and divergence at the sample position are shown in Figure~\ref{fig:psd_div}. Firstly, the full-width half maximum of the beam footprint is nearly $2\times$3~cm$^3$, suggesting that the guide is optimal for this sample size as well. The slight offset in the horizontal divergence is due to horizontal guide curvature. The double elliptical focusing and large $m$ coating of the guide results in broad beam divergences both horizontally and vertically, which contribute significantly to the $Q$ resolution. Since the contribution due to the analyzer crystal mosaic is also significant, any slits to control the primary divergence must be combined with secondary collimation to have an effect on the $Q$ resolution. 

\begin{figure}[tb]
\includegraphics[width=0.5\textwidth]{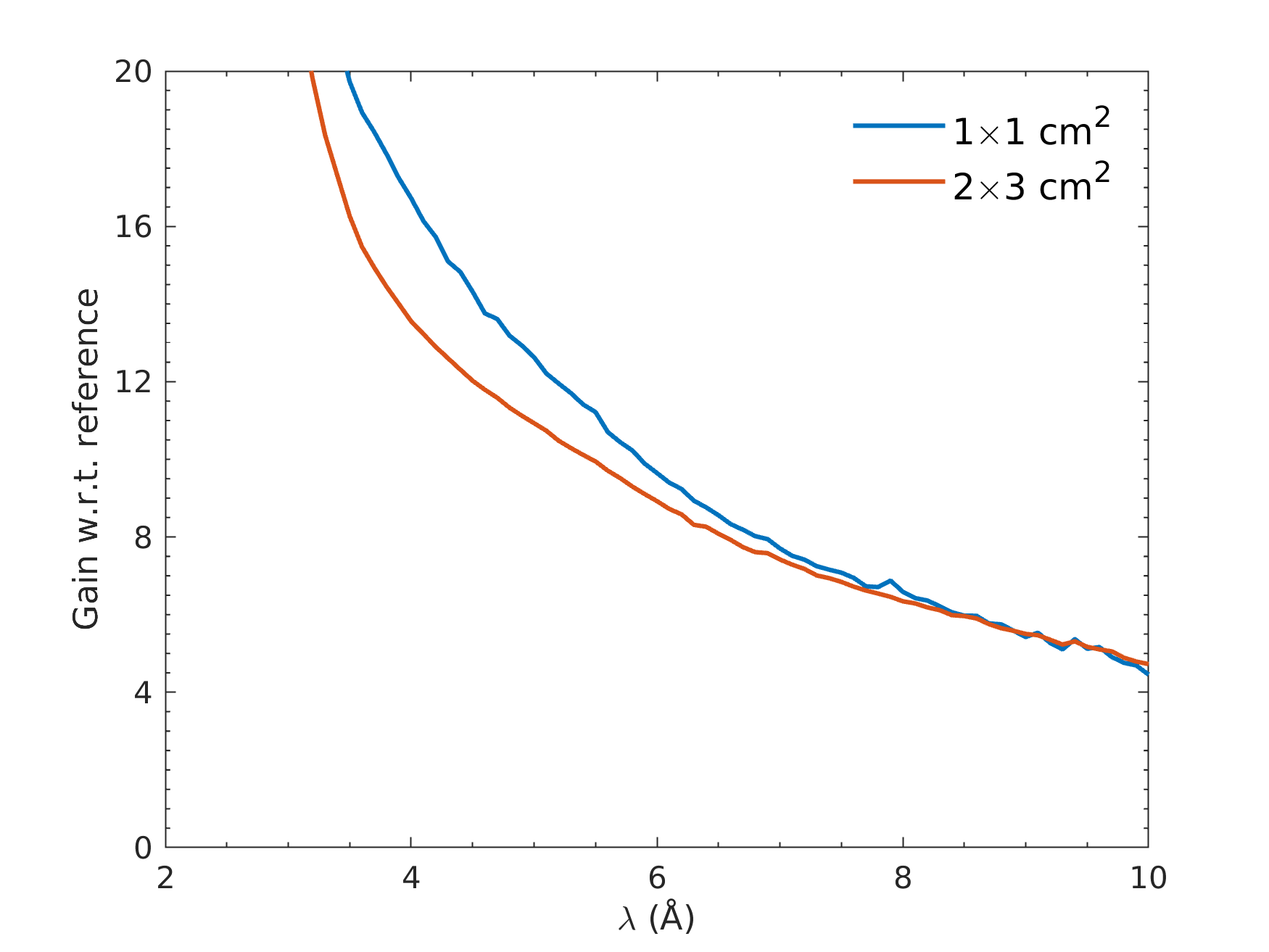}
\caption{\label{fig:primarygain} Neutron flux gain factor of SHERPA over IRIS versus wavelength for the (a) $1\times 1$~cm$^2$ (a) and (b) $2\times 3$~cm$^2$ beam areas.}
\end{figure}

The flux gain at the sample over the $1\times 1$~cm$^2$ and $2\times 3$~cm$^2$ beam areas are shown in Figure~\ref{fig:primarygain}, and estimated to be around 9.7 and 8.9 times IRIS for the wavelength band $4.5–7.6~$~\AA, respectively. This is likely to be an under-estimate as it does not include any degradation in the guide coating or misalignment that has occurred since the guide's installation nearly 40 years ago. More details on the optimization process and results may be found in \cite{Perrichon2023}.

\subsubsection{Secondary Spectrometer}

\begin{figure*}[ht]
\includegraphics[width=0.69\textwidth]{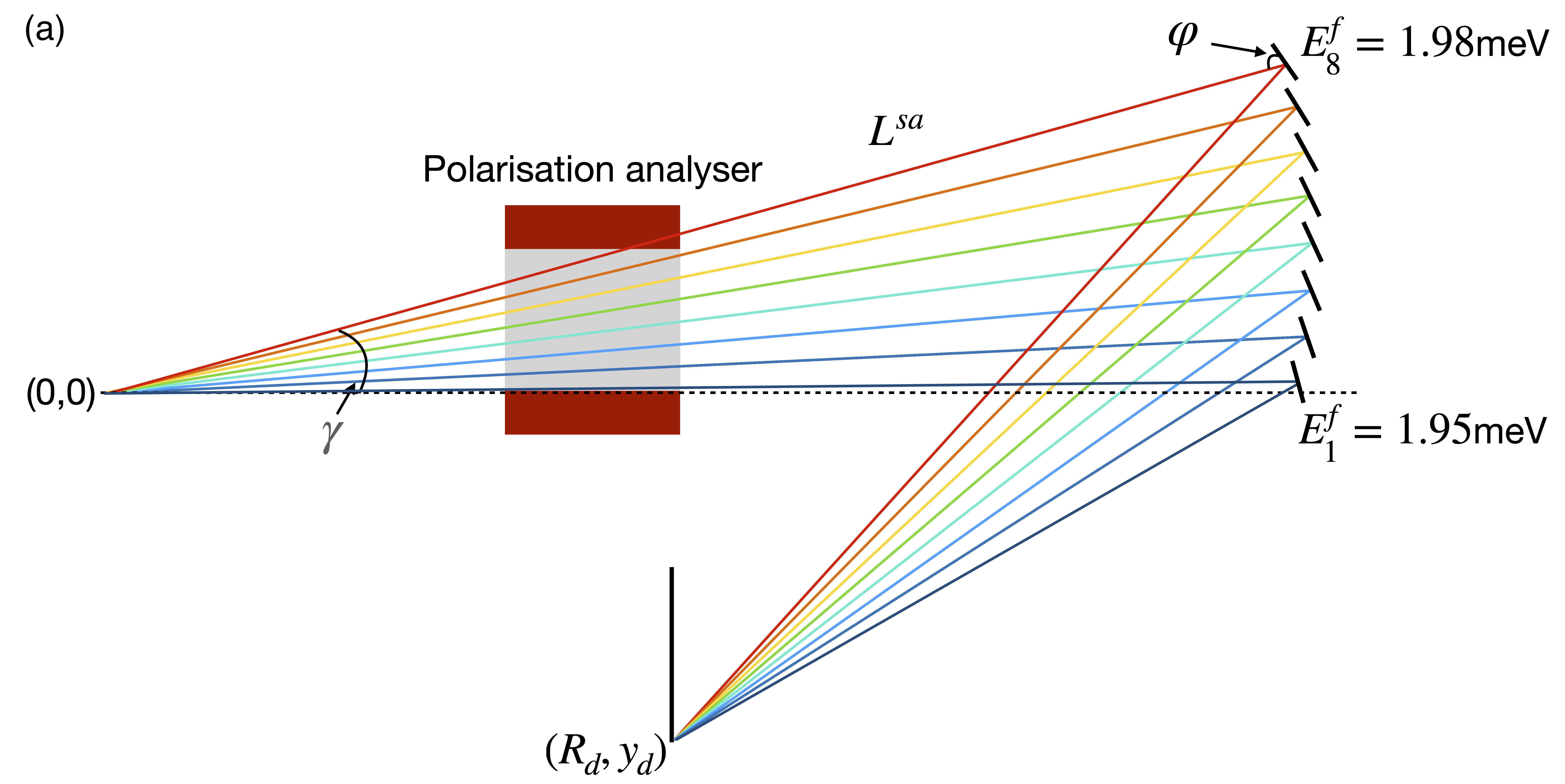}
\includegraphics[width=0.3\textwidth]{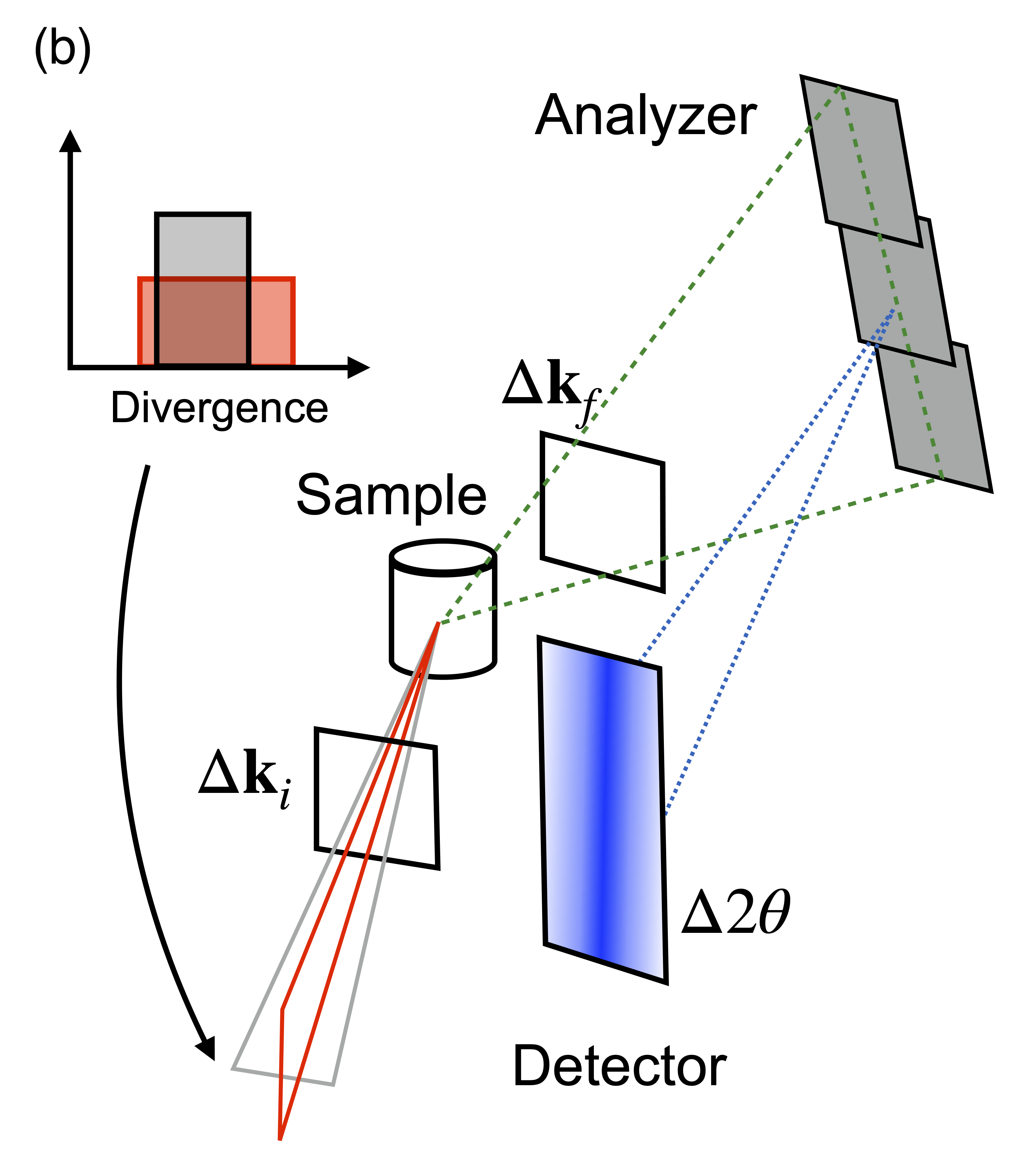}
\caption{\label{fig:secondary_layout} (a) A single channel of the SHERPA analyzer, showing the parameters discussed in the text and the planned polarization analyzer; the height of the latter is limited to the maximum height available with current technology. Only the top half of the detector is shown. The gradient in final energies due to the time-focusing geometry are indicated by the colored lines, with red representing the highest energies (longest path length) and blue the lowest (shortest). (b) Schematic of the SHERPA secondary spectrometer used for the optimization of the $Q$ resolution. The incident divergence is taken from a top-hat distribution reflecting the results of the guide simulations. The incident and final wave-vector of all neutrons hitting the detector are tracked and histogrammed to produce the distribution of $Q$ due to the beam divergence and view of the analyzer array. This is combined with the spread on the detector, predominantly due to the mosaic of the analyzer crystals, to generate the total $Q$ resolution.}
\end{figure*}

We now turn to the optimization of the secondary spectrometer. For this purpose, a simplified version of the secondary spectrometer was built in \texttt{McStas}, consisting of a single analyzer column comprising $N$ PG crystals stacked vertically, as well as a position sensitive detector (see Figure \ref{fig:secondary_layout}(a)). The analyzer array was generated as follows: the first crystal was placed at a distance $L^{\text{sa}}$ and vertical angle $\gamma$ from the sample. We considered values of $L^{\text{sa}}$ from $1.0$~m to $1.6$~m in $0.2$~m steps, while $\gamma$ was chosen such that the analyzer array lies on the opposite side of the horizontal plane to the detector, as in the original FARO geometry (see Figure~\ref{fig:Rowlands}). The crystal was then rotated by $\varphi$ such that it focused neutrons on the central pixel of the detector. Following this, the second crystal was placed below the first, avoiding overlap between the tiles. This crystal was then translated along the axis normal to the surface of the crystal to meet the time-focusing condition in Equation~\ref{eq:tf_condition} for the central pixel $z_c$ in the detector. This step was repeated sequentially for each other crystal in the array. In order to reduce the number of crystals in the analyzer, thus both lowering the cost and simplifying the mounting, most of the simulations were carried out for large, square tiles of $5\times 5$~cm$^2$; despite being much larger than the $1\times1$~cm$^{2}$ tiles typically used in indirect spectrometers, the momentum and energy resolution were not found to be strongly affected by the crystal size. A vertical angular range of $\gamma=20^\circ$ could be achieved by stacking $N=6$ crystal tiles for $L^{\text{sa}}=1$~m, and $9$ for $L^{\text{sa}}=1.6$~m. The mosaic of the crystals was chosen to be $1.7^\circ$, which corresponds to a commercially available grade, and the peak reflectivity was assumed to be $0.85$. The inelastic scattering due to the PG(002) phonons, which leads to an additional slowly-decaying tail in the final resolution, was not considered; we will return to this point in the Discussion (see Section \ref{sec:discussion}). The analyzer column was set at $2\theta = 40^\circ$ for the optimization, as this allows for direct comparison with IRIS and because the $Q$-resolution is dominated by the analyzer height at smaller angles (see section \ref{secondary spectrometer: results}).

The detectors used in the simulations were a rectangular position sensitive detector, with overall dimensions $30\times 40$ cm$^2$ and a pixel size of $4\times 4$ mm$^2$ to determine the $Q$ resolution and count rate, and another rectangular position sensitive time-of-flight detector with vertical height $0.2$ cm, pixel size $6$~mm, and width $5$ cm to determine the $E$ resolution \footnote{Using a flat rather than cylindrical detector should have relatively little effect on the estimation of the $Q$ resolution, as the typical full-width half maximum of the signal is $<10$ cm, and the inner detector radii $R_d$ are typically $> 50$ cm, meaning that $R_d\varphi\simeq 2R_d\tan{\varphi/2}$ where $R_d\varphi$ is the arc-length corresponding to the angular width $\varphi$ on a cylindrical detector and the term on the right side is the half-width for a rectangular detector.}. The main parameter in the optimization process was the central pixel coordinate $\mathbf{D}_d=(R_d,y_d)$, where $R_d$ is the radial distance from the sample axis and $y_d$ is the vertical displacement from the sample position (see Figure \ref{fig:secondary_layout}(a)). Rather than optimizing $\mathbf{D}_d$, we instead constructed a grid with $5$~cm spacings and calculated the resolutions and count rate at each point. We did not yet investigate the effect of tilting the detector from the vertical, although this is expected to further improve the energy resolution from the values quoted below. 

For all of the simulations, a uniform scatterer was used as the sample. This is expected to provide a good representation of the scattering of interest, namely the QENS component (both incoherent and coherent), which varies slowly in $Q$ for most systems. For the optimization of the analyzer geometry, the sample was set to scatter elastically, while to estimate the additional broadening at finite energy, a series of delta functions at fixed increments up to $2$~meV were simulated. The incident divergence on the sample was approximated by a set of top-hat functions with widths corresponding to those obtained from the primary spectrometer simulations (see previous section); this saves computation time while preserving good accuracy in time-of-flight and divergence. For each simulation $10^8$ neutron rays were traced, and the grid scan was parallelized over 32 CPU cores for speed.

The FWHM $\Delta E$ of SHERPA was estimated by first converting the spectra in the individual pixels of the position sensitive detector from time-of-flight to energy transfer, then summing the spectra and calculating the FWHM numerically. The data obtained for a $3$~cm tall sample was used to evaluate the energy resolution, as it is foreseen that a significant fraction of experiments will use large samples. 

To quantify the $Q$ resolution and its components, it was necessary to capture the effects of: \textit{(i)} the incident beam divergence; \textit{(ii)} the secondary divergence due to the analyzer height, and; \textit{(iii)} the analyzer crystal size and the angular spread of the reflected beam due to the crystal mosaic. For \textit{(i)} and \textit{(ii)}, a uniform scatterer fully samples the primary and secondary divergence components. For \textit{(i)} and \textit{(ii)}, the incident and final wave-vector $\mathbf{k}_i$ and $\mathbf{k}_f$ of each ray hitting the detector was recorded in the simulations (see Figure \ref{fig:secondary_layout}(b)). These $\mathbf{k}_i$ and $\mathbf{k}_f$ were combined with the weights of the simulated rays to calculate the total $Q$ distribution, which was then separated into primary and secondary components by simulating with and without the incident beam divergence. Since the $Q$ distribution is not Gaussian, particularly at small angles, we assumed the worst-case scenario of a square envelope with the FWHM given by $\sqrt{12}\sigma$, where $\sigma$ is the standard deviation. The resolution component due \textit{(iii)} was isolated by first converting the final angular spread summed over the height of the detector to a spread in $Q$. The two resolution components were then summed in quadrature to estimate the final $Q$ resolution $\Delta Q$. We note here that the overall signal observed in the detector from a uniform sample is equal to the sum from each individual column (each at its own $Q$), and hence that simulating one column at different scattering angles $2\theta$ is sufficient to estimate the $Q$ resolution. 

Finally, an estimate of the relative count-rate of the configurations was obtained by summing over all counts in the detector, then correcting for the shadowing of the crystals by a factor $s$, obtained analytically from the geometry of the secondary spectrometer. $s$ was typically $<0.1$ for most secondary spectrometer configurations.

\subsubsection{Secondary spectrometer: results\label{secondary spectrometer: results}}
\begin{figure*}[tb]
\includegraphics[width=\textwidth]{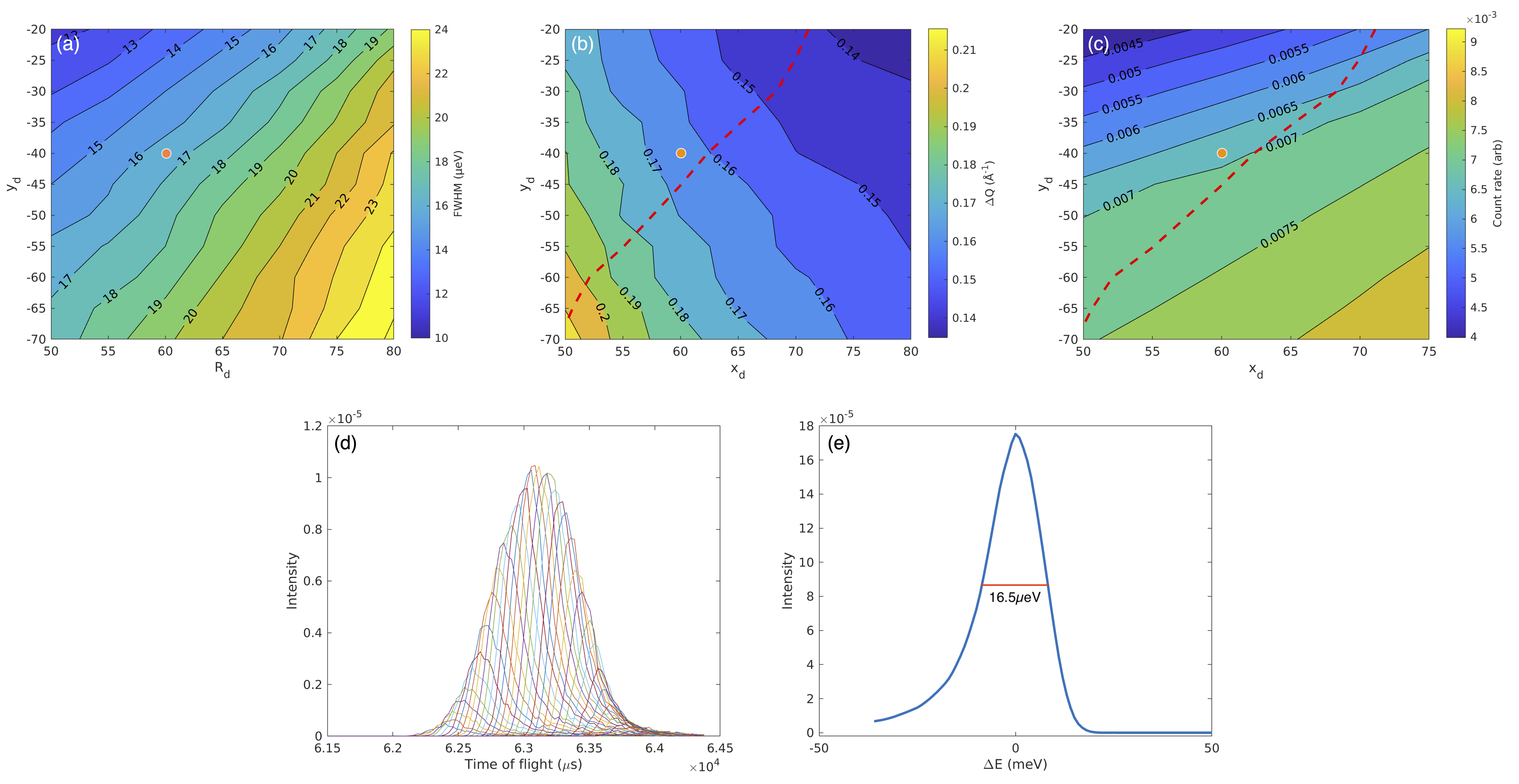}
\caption{\label{fig:resolution_maps} Maps with respect to detector position $(R_d,y_d)$ of; (a) Energy transfer resolution $\Delta E$; (b) momentum transfer resolution $\Delta Q$; and (c) count-rate. All maps assume a sample-analyzer distance $140$cm and $N=8$ crystals in the analyzer. The origin is defined as the sample position. The red contour line corresponds to the maximum resolution $\Delta E_{max}=17.5$~\textmu eV specified in Section \ref{section:specification}. The optimal position with respect to maximizing the count-rate is near this line, where the count-rate contours get steeper. The $Q$ resolution is better than $Q_{\textnormal{max}}$ over the whole range considered. (d) The curves shows the raw time of flight data in each separate pixel along the detector. (e) Each time of flight curve from (d) is analysed separately and converted into energy transfer, then summed to give this final energy transfer plot.}
\end{figure*}

The secondary spectrometer optimization was carried out by calculating maps of the momentum resolution, the energy resolution, and the count-rate versus $(R_d,y_d)$ and $L^{\text{sa}}$, then identifying the optimal detector position by maximizing the count rate subject to $\Delta E < \Delta E_{\text{max}}$ and $\Delta Q < \Delta Q_{\text{max}}$ (see Section~\ref{section:specification} and Figure~\ref{fig:resolution_maps}. It is found that the region in which both resolution components are within the specification is generally a down-pointing triangle; for $L^{\text{sa}}=100$~cm, it is not possible to satisfy both criteria at once without placing the detector in the path of the scattered beam.

The $(R_d,y_d)$-dependence of the energy and momentum resolution for $L^{\text{sa}} = 140$~cm and for a detector angle $2\theta =40^\circ$ is shown in Figure~\ref{fig:resolution_maps}. The contours for $\Delta E$ and count-rate are diagonal with a positive slope, with the resolution gradually improving (count rate decreasing) as the secondary spectrometer approaches backscattering \textit{i.e.} small $(R_d,|y_d|)$. For $\Delta Q$, the trend is the opposite, and $\Delta Q$ is smaller than $\Delta Q_{\textnormal{max}}$ for all positions considered. The ideal detector position is found by moving along the $\Delta E = \Delta E_{\text{max}}$ contour, where $Q$-resolution is traded off against count-rate. We choose to position the detector at the point where the gradient of the count rate gets steeper; $(R_d,y_d)_{\textnormal{opt}}=(65,-40)$~cm (marked by a circle in Figure~\ref{fig:resolution_maps}), where $\Delta E = 16.5$~\textmu eV and $\Delta Q=0.165$~\AA$^{-1}$. This position also provides good clearance to the scattered beam and sufficient vertical space for the polarization analyzer. At the chosen detector position, the final neutron energies range between 1.9604~meV and 1.9852~meV, corresponding to a range in $\lambda = 6.42-6.46~$\AA{} and $\varphi = 72-74^\circ$. The $\Delta E$ of 16.5~\textmu eV is also very close to the predicted $\sim 16.1$~\textmu eV for a single analyzer crystal from Equation~2 with no mosaic spread, demonstrating the validity of the time-focusing concept, at least for quasi-elastic processes. Furthermore, the resolution for a $1\times 1$~cm$^2$ sample is around $13~$\textmu eV, indicating that the primary and secondary energy resolutions are also well-matched. 

\begin{figure*}[th]
\includegraphics[width=0.38\textwidth]{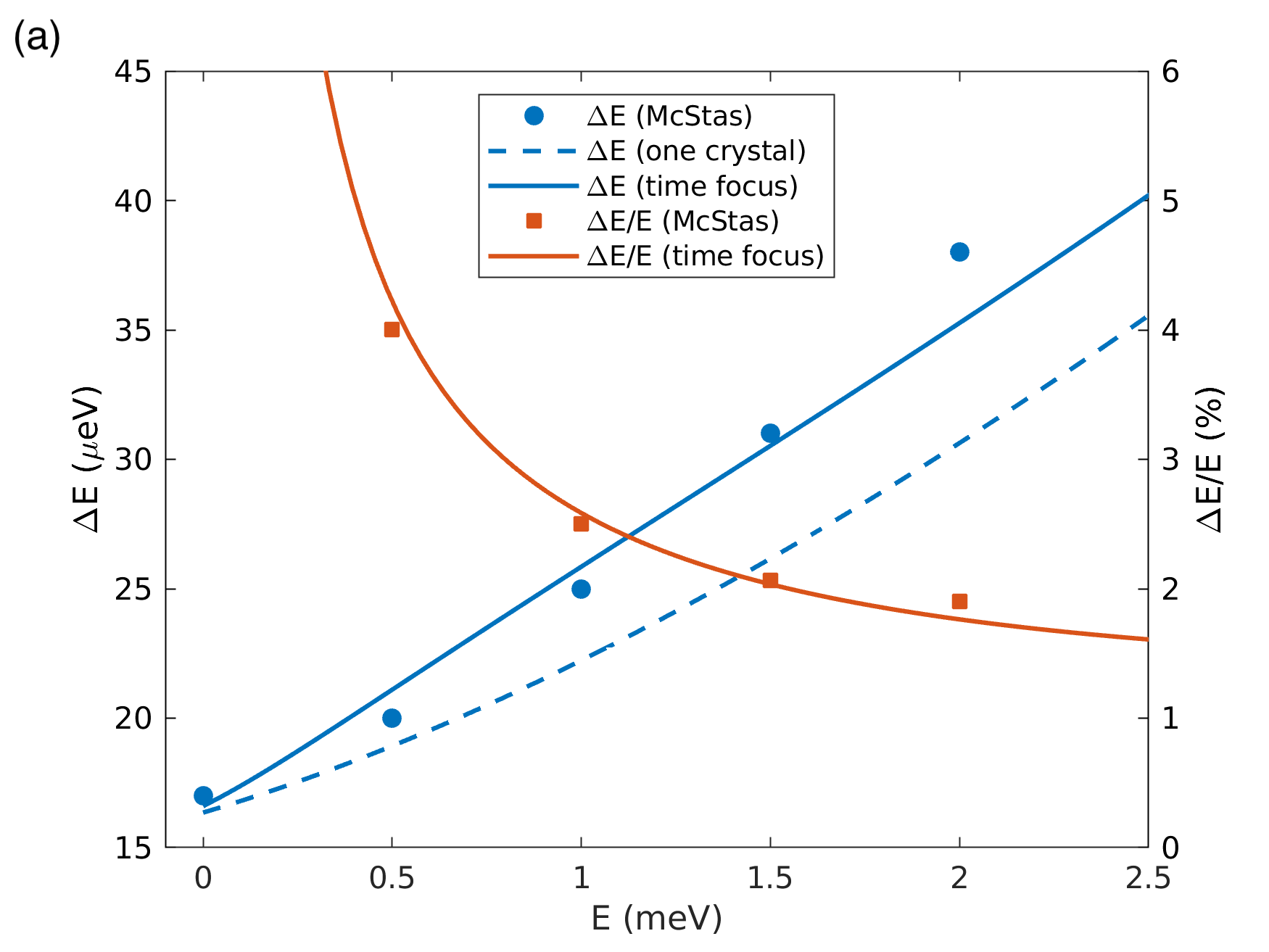}
\includegraphics[width=0.38\textwidth]{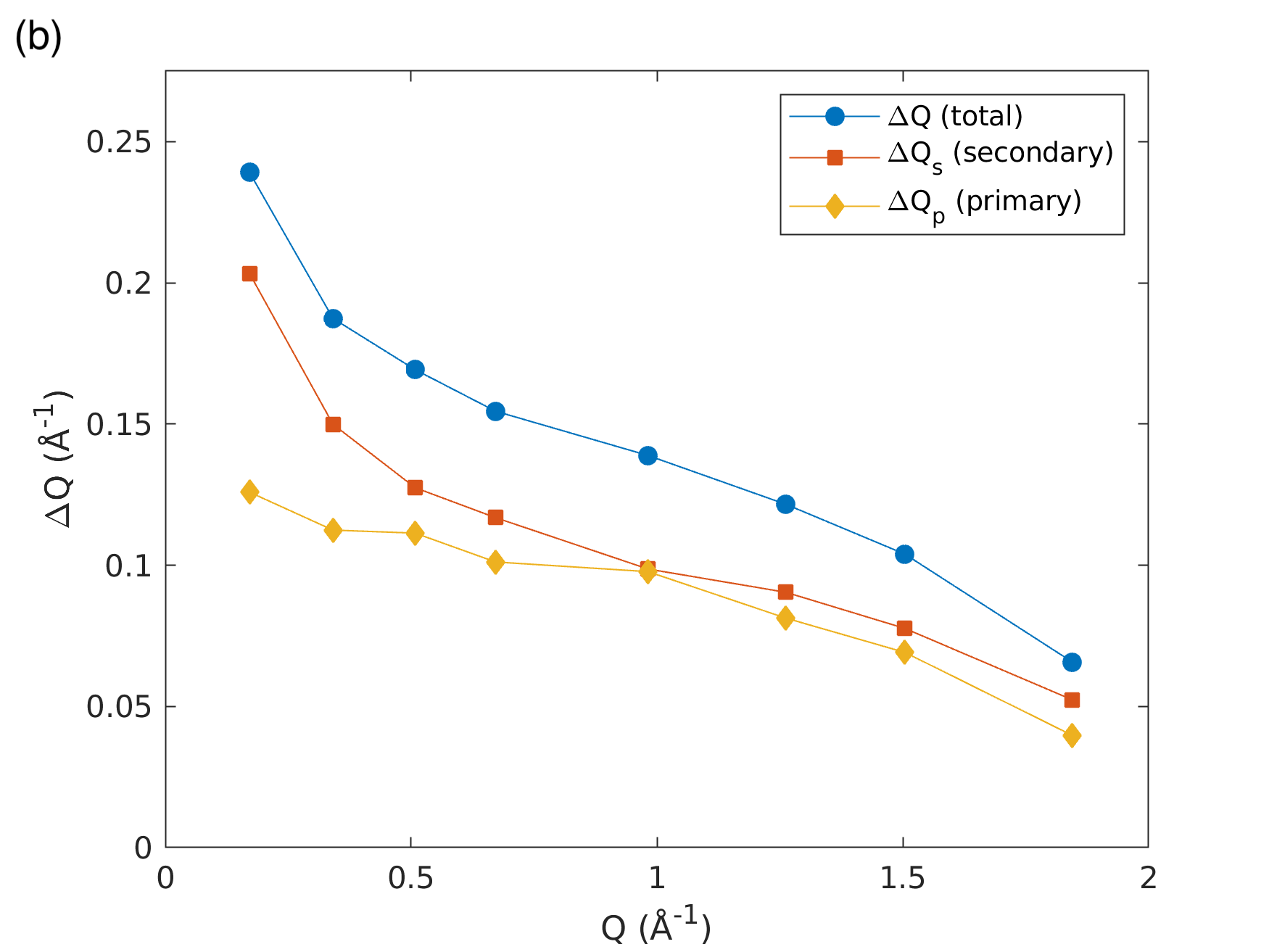}
\caption{\label{fig:res_comp} (a) Absolute energy transfer $E$ resolution $\Delta E$ (blue, left axis) as well as relative resolution $\Delta E/E$ (red, right axis). The dashed line is generated from Equation~\ref{eq:DeltaE} assuming that the dominant resolution components come from $\Delta t_i/t$ (\textit{i.e.} the moderator emission time for $E_i$) and $\Delta \theta$ (\textit{i.e.} the angular uncertainty due to finite sample, analyzer crystal, and detector pixel size). The solid line is obtained by estimating the additional uncertainty due to time de-focusing by inserting Equation~\ref{eq:tf_res} into the first term in the second line of Equation~\ref{eq:DeltaE} (b) $Q$-resolution $\Delta Q$ (blue) versus $Q$ for the optimized secondary spectrometer design, including the primary (yellow) and secondary (red) components.}
\end{figure*}

In order to investigate the evolution of the performance with $L^{\text{sa}}$, we chose to compare the detector position where $\Delta Q$ and $\Delta E$ are the same as above. The count-rate at this point is found to evolve slowly with $L^{\text{sa}}$, with the value at $L^{\text{sa}}=160$~cm only $\sim 10\%$ larger than that at $120$~cm. Since the analyzer area increases as $(L^{\text{sa}})^2$ for the same solid angle, a cost-benefit analysis therefore suggests $L^{\text{sa}}<160$~cm. On the other hand, the top of the detector for the optimal detector position at $L^{\text{sa}}=120$~cm still lies at a relatively small vertical distance $15$~cm from the scattered beam. We therefore choose $L^{\text{sa}}=140$~cm, where this distance is more than $20$~cm, as a good compromise between cost, spatial flexibility, and performance. 

We now evaluate the effect of inelastic scattering on the energy resolution; for an energy transfer $E= 0.5$~meV, we only observe a slight degradation of the resolution to around $19~$\textmu eV [Fig. \ref{fig:res_comp}]. Most of this is expected to be due to the contribution of the primary time uncertainty term in Equation~\ref{eq:DeltaE} rather than the loss of time focusing. Indeed, including only this and the angle uncertainty $\Delta \theta$ in Equation~\ref{eq:DeltaE} predicts a resolution of $18.5$~\textmu eV, close to the simulations. Increasing $E$ to $2$~meV, however, the simulated resolution starts to diverge from the estimate from Equation~\ref{eq:DeltaE} [Fig. \ref{fig:res_comp}(a), dashed line]; the former is $38$~\textmu eV, while the latter predicts $31.5~$\textmu eV. To approximate the effect of defocusing, we insert Equation~\ref{eq:tf_res} into the $\Delta t_f$ term in Equation~\ref{eq:DeltaE} using the parameters for the crystals at the top and bottom of the analyzer array, where the defocusing effect is largest. The result now shows better agreement across the range of $E$, albeit slightly overestimating the resolution at $E=0.5$~meV. The fact that the degradation of the $E$-resolution due to defocusing is small (compared to the primary contribution) even at relatively high energies, makes the time-focusing geometry the best compromise for indirect spectrometers optimized for QENS.

Turning to the momentum resolution $\Delta Q$, the resolution components at $2\theta=40^\circ$ are comparable; with the detector at the optimal position $\Delta Q_s =0.12$~\AA$^{-1}$ for the secondary and $\Delta Q_p = 0.10$~\AA$^{-1}$ for the primary, respectively. The well-matched resolution components means that flexible control of the $Q$ resolution is possible by combining primary slits and optional secondary collimation. On the other hand, moving to smaller angle, the analyzer height component is found to dominate; with analyzer at $2\theta=10^\circ$, the resolution component due to secondary spectrometer is around $0.2$~\AA$^{-1}$, while the primary contributes around $0.13$~\AA$^{-1}$. The resolution at small $2\theta$ can thus be substantially improved by limiting the vertical view of the analyzer to $\gamma = 10^\circ$ up to $2\theta\sim 30^\circ$. 

The $Q$-dependence of the resolution at the optimal detector position is given in Figure~\ref{fig:res_comp}(b). As expected, it initially decreases sharply, then more gradually in $Q$, with the resolution components well matched across most of the $Q$ range. 

\subsection{Gain versus IRIS}
The gain in count-rate of the optimized instrument versus IRIS was estimated as follows: firstly, the gain in the incident flux was approximated by the lowest gain factor from the guide simulations in Section \ref{sec:primary}; $\sim 8.9$. For the secondary spectrometer, the gain is a product of; \textit{(i)} the ratio of the solid angles of the analyzers, here $\sim 1.6$; ($1.1$ in plane and $1.4$ out of plane) \textit{(ii)} the ratio of the mosaic of the analyzer crystals $\sim 2.1$; \textit{(iii)} the reduction in the Debye angle via the $\cot{\varphi}$ term $\cot{74.5}/\cot{87.5}\simeq6.4$. The effects of secondary collimation were not considered in either case, nor was the possible degradation of the current IRIS guide with time.

The overall gain factor versus IRIS is estimated to be a factor $\sim 200$. In the case of polarized neutrons, the transmission of the polarizer and analyzer (including the possible slight shadowing due to its vertical coverage) indicates a reduction in count-rate by around a factor 10, assuming a sample that scatters equally in the spin-flip and non-spin-flip channels.


\section{Polarization}
\label{sec:polarization}
The general features of the polarization system have been described in a previous publication \cite{SHERPA_paper}, and will therefore only be briefly summarized here. The polarization of the incident beam will be achieved using a multi-channel supermirror analyzer, similar to those already used on the LET and Larmor instruments at ISIS. In this case the design close to the optimal will be a $1$~m long polarizing cavity with $4$ channels and an $m = 5.5$ coating, and will be placed a few meters upstream of the sample position \ref{fig:layout}. Such a device provides around $95\%$ polarization over the entire wavelength band for the PG(002) mode of the instrument. 

The polarization analyzer will likely be supermirror-based device set in transmission \cite{Boni2020}, with each channel containing a pair of back-to-back double-coated supermirrors separated by absorbing collimating blades \cite{SHERPA_paper,Huang2027}. Transmission-based devices offer better stability, ease of use, and performance than $^3$He. Versus reflection-based bender devices \cite{Schneider_POLANO}, they also offer lower cost and risk of systematic error due to not modifying the scattered beam phase-space. Analytical calculations following Ref. \cite{SHERPA_paper} indicate that it is possible to analyze the final energy range for PG(002) using a $20$~mm wide sample. 

The spin flipper will be of the adiabatic fast passage radiofrequency (AFP-RF) type. Preliminary simulations of the static and RF fields suggest that a $99.8\%$ efficiency is possible. The guide fields between the polarizer, flipper and sample will be provided by permanent magnets, and the field at the sample position by a set of coils. Depending on whether $XYZ$ or $Z$ (uniaxial) polarization analysis are required, the coils would either be a Helholtz pair or a the same with a quadrupolar set to generate the in-plane fields, although the latter would likely place some geometric restrictions on sample environment. The full design of the supermirror analyzer and other polarizing components will be covered in more detail in a separate publication. 

\section{Discussion}
\label{sec:discussion}
The expected performance of SHERPA means that count times in unpolarized mode should be reduced from a few hours per temperature on the current IRIS to minutes at no loss to resolution. In polarized mode, the counting times for hydrogenous samples is expected to be $<1$ hour, enabling routine polarized QENS measurements. Because of this, it is expected that polarization analysis will be used for most experiments on SHERPA, at least to check whether the assumptions that underlie unpolarized QENS data analysis are valid \cite{Sarter2024}. 


Furthermore, for parametric studies it may be desirable to alternate between polarized and unpolarized measurements, making use of the rapid changeover between the two modes. Polarized measurements acquired at selected conditions can be used to separate coherent and incoherent contributions and establish an appropriate model for the QENS spectrum, while the higher count rates available in unpolarized mode enable efficient coverage of a wider parameter space. We therefore anticipate that the high count rate of SHERPA will be used to map phase diagrams in multiple state variables \cite{Meijer2022}, or to perform high throughput QENS on multiple samples, permitting the measurement of \textit{e.g.} a broad range of isotopic contrasts or multicomponent systems. Both of these use cases necessitate careful consideration over sample environment, as frequent sample or sample environment changes are likely to be bottlenecks. A sample changer with a capacity for $>20$ samples is planned to deal with the latter, while the former will motivate the development of high pressure and temperature equipment compatible with polarized neutrons, including an optical furnace. It is also foreseen that the high count rate will permit the study of both the small and weakly scattering samples discussed in the introduction. For biological systems, it will likely be possible to measure samples as small as a few mg, while battery materials can be studied routinely; even though studies of these materials are becoming more common, they often challenge the achievable limits of signal to noise on current instruments, resulting in ambiguous information about the diffusion mechanism \cite{Gupta2020}. 

With respect to weakly scattering samples, an important point that requires further consideration is the influence of the broad tails of the instrumental resolution on the QENS spectra. These are generated by inelastic scattering from the acoustic phonon dispersion of the pyrolytic graphite crystals, and although largely suppressed by cooling the analyzer, cannot be completely eliminated. The resolution functions on existing instruments suggest that these tails are present at the level of $~1\%$, implying that only QENS signals exceeding this fraction of the elastic intensity can be isolated. One strategy for reducing the effect of the elastic line is to use polarization analysis to eliminate the coherent contribution. In disordered crystalline systems, where there is a significant diffuse nuclear component at the elastic line, this is anticipated to be especially important.

 

\section{Conclusion}
We have described the design and optimization of the SHERPA instrument, intended to replace the IRIS instrument at the ISIS Neutron and Muon Source. Using a novel time-focusing geometry for the secondary spectrometer, it is foreseen that good energy resolution and high count rates can be combined with adequate $Q$-resolution, with additional collimation providing flexibility to further improve this. The gain in count-rate over IRIS is expected to be around a factor $200$, which is almost equally due to the improved primary guide and the new novel secondary spectrometer accepting a larger wavelength band. This substantial gain should allow routine polarization analysis even for small samples. 

\section{Data Availability}
The data that supports the findings of this study are available from the corresponding author(s) upon reasonable request.

\begin{acknowledgments}
We wish to thank William Halcrow for supplying technical information on IRIS.
\end{acknowledgments}

\bibliography{refs_paper}

\end{document}